\documentclass[11pt]{article}

\usepackage{jheppub}
\usepackage{listings}
\usepackage{amsfonts}
\usepackage{amsmath}
\usepackage{amssymb}
\usepackage{amsthm}
\usepackage[mathscr]{eucal}
\usepackage{bbold}
\usepackage{braket}
\usepackage{color}
\usepackage{dsfont}
\usepackage{framed}
\usepackage{mathtools}
\usepackage{physics}
\usepackage[normalem]{ulem}
\usepackage{tensor}
\usepackage{thmtools}
\usepackage{thm-restate}
\usepackage{ulem}
\usepackage{tikz}
\usetikzlibrary{positioning, arrows.meta,arrows} % for arrow heads
\usepackage{centernot}
\usepackage[shortlabels]{enumitem}
\usepackage[a]{esvect}  % for fancier vector signs
\usepackage{slashed}
\usepackage{booktabs}
\usepackage{colortbl}

\usepackage[only,llbracket,rrbracket]{stmaryrd} %to import only llbracket and rrbracket from the package and aboid conflicts

\usepackage{yfonts}
\usepackage{float}
\usetikzlibrary{math} %needed tikz library for setting variables
\usetikzlibrary{calc}		% Calculations in tikz

\usepackage{cleveref}
\newtheorem{cor}{Corollary}
\newtheorem{lemma}{Lemma}
\newtheorem{thm}{Theorem}

\theoremstyle{definition}

\newcommand{\R}{\mathbb{R}}

\newcommand{\N}{{\sf N}}
\newcommand{\D}{\sf{D}}

\newcommand{\mL}{m_{_{\text L}}}
\newcommand{\mR}{m_{_{\text R}}}
\newcommand{\dist}[2]{\norm{#1-#2}}

\usepackage{calligra}
\DeclareMathAlphabet{\mathcalligra}{T1}{calligra}{m}{n}
\DeclareFontShape{T1}{calligra}{m}{n}{<->s*[2.2]callig15}{}

\newcommand{\ent}[1]{\mathsf{S}(#1)} % entanglement entropy
\newcommand{\be}{\begin{equation}}
\newcommand{\ee}{\end{equation}}

\newcommand{\la}{\langle}
\newcommand{\ra}{\rangle}

\newcommand{\RCM}{rCM}

\tikzstyle{startstop} = [rectangle, rounded corners, minimum width=3cm, minimum height=1cm,text centered, draw=black, fill=red!30]

\tikzstyle{process} = [rectangle, minimum width=3cm, minimum height=1cm, text centered, draw=black, fill=orange!30]
\tikzstyle{decision} = [diamond, minimum width=3cm, minimum height=1cm, text centered, draw=black, fill=green!30]

\definecolor{brg}{RGB}{70, 255,70}
\definecolor{darkgreen}{rgb}{0.1, 0.6, 0.2}
\def\GG#1{}
\def\MH#1{}
\def\VH#1{}
\def\PS#1{}
\def\GG#1{{\color{darkgreen}{#1}}}
\def\MH#1{{\color{orange}{#1}}}
\def\VH#1{{\color{magenta}{#1}}}
\def\PS#1{{\color{blue}{#1}}}

\preprint{BRX-TH-6729}

\title{\boldmath %The contraction map as a convex program: completeness, integrality and more
Real contraction maps and holographic entropy inequalities}
\author[a]{Guglielmo Grimaldi,}
\author[a]{Matthew Headrick,} 
\author[b]{Veronika E.\ Hubeny,}
\author[c]{and Pavel Shteyner}

\affiliation[a]{Martin Fisher School of Physics, Brandeis University, Waltham MA 02453, USA}
\affiliation[b]{Center for Quantum Mathematics and Physics (QMAP)\\ Department of Physics \& Astronomy, University of California, Davis CA 95616, USA}
\affiliation[c]{Department of Mathematics, Technion - Israel Institute of Technology, Haifa, 32000, Israel}
\emailAdd{ggrimaldi@brandeis.com}
\emailAdd{headrick@brandeis.edu}
\emailAdd{veronika@physics.ucdavis.edu}
\emailAdd{p.shteyner@campus.technion.ac.il}

\abstract{
All known holographic entropy inequalities (HEIs) have been proven using a combinatorial device called a contraction map. A longstanding question is whether this method is complete: Does every HEI necessarily admit a contraction map? Contrary to a previous claim, we give a counterexample to show that the answer is no. We then define a simple generalization, which we call a ``real contraction map'', and prove that every HEI does admit a real contraction map. Since finding such a map constitutes a convex program, this formulation brings numerical advantages for certifying, as well as refuting, HEIs.
\newline\newline
A video abstract is available at \url{https://youtu.be/6hyK9f3e378}.
}

\begin{document}

\maketitle

\section{Introduction}

The Ryu-Takayanagi (RT) formula \cite{Ryu:06b20v,Ryu:2006ef} reveals a direct connection between information and spacetime geometry in semiclassical gravity. Specifically, in the context of the AdS/CFT correspondence, in static states in the classical Einstein-gravity limit, we have for the entropy of a region $A$ of a boundary constant-time slice,
\be
\ent A = \min_{\gamma\sim A}\frac{|\gamma|}{4G_{\rm N}}\,,
\ee
where the minimum is over hypersurfaces $\gamma$ of the corresponding bulk constant-time slice that are homologous to $A$. The geometric nature of the formula implies many properties of the entropy. Some of these properties are general properties of entropies in quantum mechanics, such as strong subadditivity (SSA) \cite{Headrick:2007km,Headrick:2013zda}:
\be\label{eq:SSA}
\ent{12}+\ent{23}\ge \ent{2}+\ent{123}
\ee
where we write $\ent{12}$ for $\ent{A_1A_2}$, etc.\ and the $A_i$ refer to disjoint regions.
Such general properties constitute checks on the RT formula, and show how quantum mechanics is built into spacetime geometry in quantum gravity. Other properties are not general properties of entropies, and instead reveal special constraints on semiclassical states in quantum gravity. An example is the monogamy of mutual information (MMI) inequality \cite{Hayden:2011ag,Headrick:2013zda},
\be\label{eq:MMI}
\ent{12}+\ent{23}+\ent{13}\ge \ent{1}+\ent{2}+\ent{3}+\ent{123}\,,
\ee
which shows that mutual information is superadditive in this context.

Linear inequalities on entropies that are implied by the RT formula are called \emph{holographic entropy inequalities} (HEIs). Given $\N$ disjoint regions $A_1,\ldots,A_\N$, there are $\D = 2^\N - 1$ combinations of regions for which we can compute the entanglement entropy. (We do not consider the empty set, hence the minus one.) We can collect these values into a vector
\begin{equation}\label{eq:entropy-vector}
    \vec{\mathsf{S}} = (\ent{1}, \ent{2}, \dots, \ent{12\dots \N}) \in \mathbb{R}^{\D}\,.
\end{equation}
This vector is known as the \emph{entropy vector} and it lives in  \emph{entropy space}. The HEIs for $\N$ regions constrain the set of allowed entropy vectors by defining the so-called \emph{holographic entropy cone} (HEC) $H_\N$, a convex polyhedral cone in entropy space \cite{Bao:2015bfa}.

The facets of $H_\N$ are defined by the \emph{primitive} HEIs, which are HEIs that cannot be written as positive linear combinations of other HEIs. For example, for $\N=3$, MMI is a primitive HEI, but SSA is not, since it is a sum of MMI and the subadditivity inequality $\ent{1}+\ent{3}\ge \ent{13}$. Tens of thousands of distinct primitive HEIs are known, for up to six regions \cite{Hernandez-Cuenca:2023iqh,hecdata}, in addition to two infinite families for an arbitrary number of regions \cite{Czech:2024rco}. However, the underlying principles determining their exact form remain to be understood.

Remarkably, the study of $H_\N$ can be reduced to a problem in graph theory \cite{Bao:2015bfa}. Specifically, consider an undirected weighted graph with $\N+1$ terminals (also referred to as boundary or external vertices) labelled $1,\ldots,\N+1$. Given a subset of the terminals $X\subseteq[\N]:=\{1,\ldots,\N\}$, we write $\ent{X}$ for the minimal weight of a cut for the terminals with labels in $X$. (See section \ref{sec:review} for the definition of a cut and the weight of a cut.) $\mathsf{S}$ thus defines a function on the power set $2^{[\N]}$, or equivalently a point in the same $\D$-dimensional entropy space defined in \eqref{eq:entropy-vector}. This function (or point) is subject to the same inequalities as the RT entropies, namely the HEIs. Furthermore, varying the topology and weights of the graph, with fixed number of terminals, fills out the same cone $H_\N$ as the RT entropies. This drastic reduction from the infinite-dimensional space of bulk geometries to the finite-dimensional space of weighted graphs is immensely useful for studying HEIs and the structure of the HEC.

The basic tool for finding HEIs is a combinatorial device called a contraction map \cite{Bao:2015bfa}. Consider a candidate inequality (not necessarily an HEI) of the form
\be\label{ineqexample}
\sum_{n=1}^{\mL}\ent{X_n}\ge \sum_{n=1}^{\mR}\ent{Y_n}\,,
\ee
where each $X_n$ and $Y_n$ is a non-empty subset of $[\N]$ (not necessarily distinct, i.e.\ the same subset may appear multiple times on either the left- or right-hand side). A contraction map is a map from $\{0,1\}^{\mL}$ to $\{0,1\}^{\mR}$ that is a contraction with respect to the Hamming (or $\ell^1$) distance, and obeys certain boundary conditions that depend on the sets $X_n,Y_n$ appearing in the inequality. A fundamental result states that, if a contraction map exists, then \eqref{ineqexample} is an HEI \cite{Bao:2015bfa}.

In \cite{Grimaldi:2026lbq,Czech:2026zca}, a number of combinatorial and majorization-related properties of (superbalanced\footnote{A superbalanced entropy inequality is one for which every region appears the same number of times on the two sides, and every pair of regions also appears together the same number of times on the two sides. Superbalanced HEIs are the ones to which the majorization test applies. It was previously believed that all primitieve HEIs except subadditivity and Araki-Lieb were superbalanced; however, this was recently shown not to be the case \cite{Ju:2026lyu}.}) contraction-provable HEIs were proven. In particular, it was shown that every such inequality obeys a certain criterion called the ``majorization test'' \cite{Grimaldi:2025jad}. The majorization test was motivated by the question of whether HEIs are likewise obeyed by entropies calculated using the Hubeny-Rangamani-Takayanagi (HRT) covariant holographic entanglement entropy formula relevant in the more general time-dependent context \cite{Hubeny:2007xt}. In particular, an inequality that passes the majorization test cannot be violated in a certain class of time-dependent backgrounds. The statement that all contraction-provable HEIs pass the majorization test thus provides evidence that HRT entropies do indeed obey the HEIs.

An obvious question at this point is whether every HEI admits a contraction map. As an empirical fact, every known primitive HEI does so. However, there is an obvious lamppost issue here, as contraction maps are currently the only known way to certify HEIs. In fact, as we will show, the answer intriguingly depends on how one defines a contraction map: while according to the conventional definition, which we will call \emph{integral contraction map} (iCM), the answer is (perhaps surprisingly) ``no'', a more general definition reassuringly gives ``yes''.

In this paper we accomplish three main tasks related to these issues:
\begin{itemize}
\item We give a simple example of an HEI that does \emph{not} admit an iCM, answering the above question in the negative. The paper \cite{Bao:2025sjn} claimed a proof that all HEIs admit an iCM. Our counterexample shows that there must be an error in the proof. (We have not attempted to identify the error.)
\item We define a slight generalization of the notion of a contraction map, essentially replacing the codomain, which for an iCM is the discrete set $\{0,1\}^{\mR}$, by its convex hull, the solid hypercube $[0,1]^{\mR}$. We call this a \emph{real contraction map} (\RCM). We extend the proof of \cite{Bao:2015bfa} to show that any inequality admitting an \RCM\ is an HEI. Given an entropy inequality, finding an {\RCM} is a convex program.
\item We show conversely that every HEI admits an \RCM. The proof is by contradiction: given a candidate inequality for which an \RCM\ does \emph{not} exist, we prove the existence of a weighted graph whose min cut function violates the inequality, proving that the candidate inequality is \emph{not} an HEI.
\end{itemize}
There are various other definitions and results along the way.

A forthcoming paper \cite{Grimaldi:2026hopefully} will extend the results of \cite{Grimaldi:2026lbq} concerning iCMs to rCMs, and in particular show that the existence of an rCM is sufficient for an inequality to pass the majorization test, settling the remaining open conjectures stated in that paper.

This paper is organized as follows. In section \ref{sec:review}, we review the relevant definitions and facts about entropy inequalities and iCMs. In section \ref{sec:counterexample}, we exhibit the counterexample HEI that does not admit an iCM. In section \ref{sec:splitting}, we show that the same inequality does admit an iCM if rewritten with its RHS terms split. Studying this example will lead us, in section \ref{sec:fCM}, to define \emph{fractional contraction maps}. In section \ref{sec:RCM}, we define {\RCM}s and show that the existence of an \RCM\ implies that an inequality is an HEI. In section \ref{sec:proof}, we prove the converse: every HEI admits an \RCM. In section \ref{sec:realizable}, we show that an \RCM\ defined on so-called ``realizable'' bit-strings can be extended to one defined on the full set $\{0,1\}^{\mL}$. Finally, we conclude in section \ref{sec:discussion} with a discussion of open problems.

\section{Background}
\label{sec:review}

In this section, we recall the key background material for the rest of the paper, including the min cut function, entropy inequalities, and contraction maps. For concreteness we will work in the setting of graphs, but our statements can straightforwardly be translated into the holographic setting of Riemannian manifolds with boundary.

\subsection{Min cut function}

We fix a positive integer $\N$, and use the index $i$ (labelling the ``parties'' $A_i$) to run from 1 to $\N+1$. Given a subset $X\subseteq[\N]$, we define the characteristic function $\chi_X:[\N+1]\to\{0,1\}$ as follows:
\be
\chi_X^i:=\begin{cases}1\,,\quad i\in X\\0\,,\quad i\notin X\end{cases}\,.
\ee

Let $G=(V,T, E,w)$ be a weighted undirected graph, with vertex set $V$, terminal set $T=\{A_1,\ldots,A_{\N+1}\}\subseteq V$, edge set $E$, and weight function $w:E\to\R^+$. An edge can be written $e$ or $\ev{v_1v_2}$, where $v_1,v_2$ are the adjoining vertices. Given a set $X\subseteq[\N]$, we write $A_X:=\{A_i \, |\, i\in X\}$. A \emph{cut} for $X$ is a set of vertices $C\subset V$ such that $C\cap T=A_X$. We write $\mathcal{C}_X$ for the set of cuts for $X$. The \emph{boundary} of $C$ is the set of edges $\partial C:=\{\ev{v_1v_2}|v_1\in C,v_2\notin C\}$. The \emph{weight} of $C$ is the total weight of its boundary, $W(C):=\sum_{e\in\partial C}w(e)$. From this we define the min cut function $\mathsf{S}:2^{[\N]}\to\R^+$,
\be\label{SdefC}
\ent{X}:=\min_{C\in\mathcal{C}_X}W(C)\,.
\ee

It is often convenient to represent a cut $C$ using a binary function $\phi:V\to\{0,1\}$, with $\phi(v)=1$ if $v\in C$ and $\phi(v)=0$ if $v\notin C$. We thus define $\Phi_X$ as the set of functions corresponding to the cuts in $\mathcal{C}_X$:
\be
\Phi_X:=\left\{\phi:V\to\{0,1\}\left|\,\forall i\in[\N+1]\,,\,\phi(A_i)=\chi_X^i\right\}\right..
\ee
The weight of the corresponding cut can then be written in terms of $\phi$:
\be\label{Wdef}
W[\phi]:=
\sum_{\ev{v_1v_2}\in E}
w(\ev{v_1v_2})\,|\phi(v_1)-\phi(v_2)|\,.
\ee
We then have:
\be\label{Sdef}
\ent{X}=\min_{\phi\in\Phi_X}W[\phi]\,.
\ee

\subsection{Entropy inequalities}
\label{sec:inequalities}

By ``entropy inequality'' we mean a statement of the form
\be\label{example}
\sum_{n=1}^{\mL}\alpha_n\ent{X_n}\ge
\sum_{n=1}^{\mR}\beta_n\ent{Y_n}\,,
\ee
where the coefficients $\alpha_n,\beta_n$ are positive and each $X_n$ and $Y_n$ is a non-empty subset of $[\N]$. (This definition, with coefficients, is slightly more general than the one in the introduction, \eqref{ineqexample}.) We use ``LHS'' to refer to the left-hand side of the inequality as written in \eqref{example}, i.e.\ the larger side, and ``RHS'' to refer to the smaller side. An \emph{$\N$-party holographic entropy inequality} (HEI) is an entropy inequality that is valid for the min cut function of any weighted graph with $\N+1$ terminals.

There are two canonical forms for entropy inequalities that are often encountered in the literature. In \emph{reduced} form, all the $X_n$s and $Y_n$s are distinct. On the other hand, in \emph{unit} form all the coefficients $\alpha_n,\beta_n$ are equal to 1 (as in \eqref{ineqexample}); some of the $X_n$s may be equal, and some of the $Y_n$s may be equal, but the $X_n$s are distinct from the $Y_n$s. (The HEIs \eqref{eq:SSA} and \eqref{eq:MMI} are written in both unit and reduced form.) Any inequality can be written in reduced form, and any rational inequality (inequality with rational coefficients) can be written in unit form. Rational inequalities play a special role in the study of HEIs, since it can be shown that every primitive HEI (corresponding to a facet of the HEC) is rational \cite{Bao:2015bfa}.

\subsection{Contraction maps}

Given an entropy inequality and a vector $x\in\R^{\mL}$, we write its $n$th component as $x_n$, and similarly for $y\in\R^{\mR}$. The weighted $\ell^1$ norms are
\be\label{distdef}
\norm{x}_\alpha:=\sum_{n=1}^{\mL}\alpha_n|x_n|\,,\qquad
\norm{y}_\beta:=\sum_{n=1}^{\mR}\beta_n|y_n|\,.
\ee
For $i\in[\N+1]$, the \emph{occurrence vectors} $x^{(i)},y^{(i)}$ are defined by
\be\label{eq:occurence_vectors}
x^{(i)}_n:=\chi_{X_n}^i\,,\qquad
y^{(i)}_n=\chi_{Y_n}^i\,.
\ee
(Since $\N+1$ is not an element of any of the $X_n$ or $Y_n$, clearly $x^{(\N+1)}=0^{\mL}$, $y^{(\N+1)}=0^{\mR}$.) An \emph{integral contraction map} (iCM) for an entropy inequality is a map $f:\{0,1\}^{\mL}\to\{0,1\}^{\mR}$ obeying the following conditions:\footnote{A slightly different definition of contraction map takes as the domain the set of so-called realizable bit-strings. See appendix A of \cite{Grimaldi:2026lbq} and section \ref{sec:realizable} for the definition of realizable bit-strings and more discussion on them.}
\begin{align}
\label{CMdef}
\forall\, i\in[\N+1]\,,&\quad f(x^{(i)})=y^{(i)}\\
\label{CMdef2}
\forall\, x,x'\in\{0,1\}^{\mL}\,,&\quad\dist{f(x)}{f(x')}_\beta\le \dist{x}{x'}_\alpha \,.
\end{align}
We refer to \eqref{CMdef} as the ``boundary conditions'' and to \eqref{CMdef2} as the ``contractive conditions''. Even though such maps have simply been called ``contraction maps'' in the literature so far, here we add the qualifier ``integral'' to distinguish them from the fractional and real contraction maps we will define later in the paper.

It is sufficient to enforce the contractive condition only on neighboring pairs of bit-strings, that is pairs that differ at exactly one position, because the remaining ones follow from the triangle inequality. Thus, defining $e_{(n)}$ as the bit-string with component 1 at position $n$ and 0 everywhere else, and the set of (ordered) pairs
\be\label{eq:Pn}
P_n:=\left\{(x,x')\left|x,x'\in\{0,1\}^{\mL}\,,\,x-x'=e_{(n)}\right.\right\},
\ee
the condition \eqref{CMdef2} is equivalent to
\be\label{neighboring}
\forall\,n\in[\mL]\,,(x,x')\in P_n\,,\quad
\dist{f(x)}{f(x')}_\beta\le\alpha_n\,.
\ee

It was shown in \cite{Bao:2015bfa} that the existence of an iCM implies that the given inequality is an HEI. We recall the proof here as it will be useful to us later in the paper.

\begin{thm}\label{thm:iCM}
An entropy inequality admitting an iCM is an HEI.
\end{thm}
\begin{proof}
Fix a graph $G$. For each $n\in[\mL]$, let $\hat\phi_n$ be a minimizer for \eqref{Sdef} for the LHS term $\ent{X_n}$ for $G$. This defines a map $\hat\phi:V\to\{0,1\}^{\mL}$. We then have
\be\label{LHS=}
\text{LHS} = \sum_{n=1}^{\mL}\alpha_nW[\hat\phi_n]
=\sum_{\ev{v_1v_2}}w(\ev{v_1v_2})\dist{\hat\phi(v_1)}{\hat\phi(v_2)}_\alpha\,.
\ee
Since $\hat\phi_n\in\Phi_{X_n}$, for any $i\in[\N+1]$, $\hat\phi(A_i)=x^{(i)}$.

Now, given the iCM $f$, we define the function $\tilde\phi:V\to\{0,1\}^{\mR}$ by $\tilde\phi=f\circ\hat\phi$. For all $i\in[\N+1]$, we have $\tilde\phi(A_i)=f(x^{(i)})=y^{(i)}$, hence $\tilde\phi_n\in\Phi_{Y_n}$. Therefore $\ent{Y_n}\le W[\tilde\phi_n]$ and
\be\label{RHS}
\text{RHS}\le \sum_{n=1}^{\mR}\beta_nW[\tilde\phi_n]\,.
\ee
The right-hand side of \eqref{RHS} can be decomposed as follows:
\be\label{decomposeRHS}
\sum_{n=1}^{\mR}\beta_nW[\tilde\phi_n]=
\sum_{\ev{v_1v_2}}w(\ev{v_1 v_2})\sum_{n=1}^{\mR}\beta_n\left|\tilde\phi_n(v_1)-\tilde\phi_n(v_2)\right|.
\ee
For the inner sum on the right-hand side, we have
\be\label{expandinner}
\sum_{n=1}^{\mR}\beta_n\left|\tilde\phi_n(v_1)-\tilde\phi_n(v_2)\right| =
\dist{\tilde\phi(v_1)}{\tilde\phi(v_2)}_\beta \le\dist{\hat\phi(v_1)}{\hat\phi(v_2))}_\alpha\,,
\ee
where in the last inequality we used the contractive property of $f$. Combining \eqref{LHS=}--\eqref{expandinner} shows that LHS $\ge$ RHS.
\end{proof}

\subsection{Operations on inequalities \& contraction maps}
\label{sec:ops}

There are various ways to manipulate and combine entropy inequalities to obtain equivalent ones. For example, we can rearrange the terms on the LHS and on the RHS, or we can multiply all the coefficients by the same positive number. These operations clearly preserve the existence of an iCM.

We also have the operations of merging and splitting terms, e.g.\ writing $\ent{12}+\ent{12}$ as $2\ent{12}$ or vice versa. Consider first the operation of merging repeated terms on the LHS. For concreteness, suppose the first $k$ terms are repeated, $X_1=\cdots=X_k$, and we replace $\alpha_1\ent{X_1}+\cdots+\alpha_k\ent{X_k}$ with $\tilde\alpha_1\ent{X_1}$, where $\tilde\alpha_1=\alpha_1+\cdots+\alpha_k$. Let $g_{\rm L}:\{0,1\}^{\mL-k+1}\to\{0,1\}^{\mL}$ be the ``repeating'' map that takes a bit-string $\tilde x\in\{0,1\}^{\mL-k+1}$ and repeats the first bit $k$ times, while leaving the other bits unchanged, to obtain a bit string $g_{\rm L}(\tilde x)\in\{0,1\}^{\mL}$. The map $g_{\rm L}$ takes each LHS occurrence vector $\tilde x^{(i)}$ for the merged inequality to the corresponding occurrence vector $x^{(i)}$ for the original inequality. It is also an isometry with respect to the respective weighted $\ell^1$ distances on its domain and codomain. Therefore, if $f$ is an iCM for the original (split) inequality, then $f\circ g_{\rm L}$ is an iCM for the new (merged) inequality.

Similarly, splitting a term on the RHS of an inequality into repeated terms, for example writing $2\ent{12}$ as $\ent{12}+\ent{12}$, preserves the property of admitting an iCM. Letting $g_{\rm R}$ be the same repeating map as above, but now operating on the RHS bit-string, if $f$ is an iCM for the original (merged) inequality then $g_{\rm R}\circ f$ is one for the split inequality.

What about the other directions, splitting terms on the LHS and merging them on the RHS? These operations, although completely innocent at the level of the inequality (and of course preserving the property of being an HEI) do not, in fact, necessarily preserve the property of admitting an iCM. The following example, which is a sum of two instances of the MMI inequality, was given in \cite{Grimaldi:2026lbq}:
\begin{equation}\label{eq:MMIplusMMI}
       2  \ent{12} + \ent{23} + \ent{13}  + \ent{24} + \ent{14} \ge
    { 2 \ent{1} + 2 \ent{2} + \ent{3} + \ent{123}+ \ent{4} + \ent{124} } \, .
\end{equation}
Written as it is in reduced form, this inequality does not admit an iCM. However, if we split the RHS terms so they have unit coefficients, then the same inequality \emph{does} admit an iCM. We will see another example in section \ref{sec:splitting}; other examples and further discussion can be found in \cite{Avis:2021xnz,Grimaldi:2026lbq}. Much of this paper will be devoted to fixing this flaw in the definition of the iCM.

Finally, we can also add two entropy inequalities, by concatenating their LHS and RHS terms: if the initial inequalities admit iCMs $f_1,f_2$, then an iCM $f$ for the resulting inequality can be constructed by a direct sum: $f(x_1,x_2)=(f_1(x_1),f_2(x_2))$, where $x_1,x_2$ are bit strings for the two initial inequalities respectively. (An iCM for the inequality \eqref{eq:MMIplusMMI}, written in unit form, can be obtained in this way from the iCM for MMI.)

\section{An HEI not admitting an integral contraction map}
\label{sec:counterexample}

Consider the following $\N=3$ entropy inequality\footnote{Notice that the inequality \eqref{counterexample} can be written very simply, as $-I_3(1:2:3)\le \ent{23}$, in terms of the negative tripartite information $-I_3(1:2:3):=\ent{12}+\ent{13}+\ent{23}-\ent{1}-\ent{2}-\ent{3}-\ent{123}$ (which is non-negative holographically by the MMI inequality \eqref{eq:MMI}).}
\begin{equation}\label{counterexample}
     \ent{1} + \ent{2} + \ent{3} +\ent{123} \ge \ent{12} + \ent{13} \,.
\end{equation}
The inequality is an HEI, since it can be written as a positive linear combination of instances of the subadditivity and Araki-Lieb inequalities; specifically, it is half the sum of the following inequalities:
\begin{align}\label{SAAL1}
\begin{split}
\ent{1}+\ent{2}&\ge\ent{12}\\
\ent{1}+\ent{3}&\ge\ent{13}\\
\ent{2}+\ent{123}&\ge\ent{13}\\
\ent{3}+\ent{123}&\ge\ent{12}\,.
\end{split}
\end{align}
Therefore, \eqref{counterexample} is
valid not just for holographic states but in fact for general quantum states.

Nonetheless, no iCM exists for \eqref{counterexample}, as we will now demonstrate. The boundary conditions are:
\begin{equation}
    f(1001) = 11\,, \quad f(0101) = 10\,, \quad f(0011) = 01\,, \quad f(0000) = 00\,.
\end{equation}
Consider the bit string $x = 0001$. This bit string has Hamming distance 1 to all the occurrence vectors above. To be a contraction, the value $f(0001)$ must simultaneously satisfy:
\begin{align}\label{counterexampleconstraint1}
\begin{split}
    &\dist{f(0001)}{ 11} \leq 1\,, \quad \dist{f(0001)}{10} \leq 1\\
    &\dist{f(0001)}{ 01} \leq 1\,, \quad \dist{f(0001)}{ 00} \leq 1\,.
\end{split}
\end{align}
The above system has no integral solution, and thus no iCM exists.\footnote{Since $x = 0001$ is a realizable bit-string, an iCM does not exist even if we restrict the search to realizable bit-strings only.} As far as we know, this is the first example of a unit-form HEI that does not admit an iCM. This example shows that the existence of an iCM is only a sufficient, and not a necessary, condition for a unit-form inequality to be an HEI.\footnote{Since it is constructed from subadditivity and Araki-Lieb inequalities, the reader might wonder whether this iCM completeness counterexample somehow hinges on either the lack of balance or its holography-agnostic nature.  In Appendix \ref{sec:noiCMforMMIsum} we demonstrate that this is not the case, by presenting an analogous construction based on a sum of MMIs, which then provides a holography-specific superbalanced counterexample.} (Note that the proof of completeness of iCMs claimed in \cite{Bao:2025sjn} applied to general unit-form entropy inequalities.)

\section{Splitting terms on the RHS}
\label{sec:splitting}

Recall that \eqref{counterexample} is half the sum of the inequalities in \eqref{SAAL1}. Each of the latter inequalities certainly admits an iCM. As we discussed in subsection \ref{sec:ops}, iCMs can be combined by direct sum to obtain an iCM for the sum of the corresponding inequalities, and dividing by 2 does not affect the iCM. From this, it seems that the inequality \eqref{counterexample} should admit an iCM. Indeed it does, but only if we do \emph{not} recombine the repeated terms on the RHS. In other words, we should write the inequality in the following way:
\begin{equation}\label{splitright}
    \ent{1} + \ent{2} + \ent{3} + \ent{123} \geq  \frac12\ent{12} + \frac12\ent{12} + \frac12\ent{13} + \frac12\ent{13}\,.
\end{equation}
Compared to the original inequality \eqref{counterexample}, the codomain is now larger, $f: \{0,1\}^4 \to \{0,1\}^4$, and the boundary conditions are
\begin{equation}
    f(1001) = 1111\,, \quad f(0101) = 1100\,, \quad f(0011) = 0011\,, \quad f(0000) = 0000\,.
\end{equation}
The larger codomain gives us more flexibility in satisfying the contractive property. Consider once again the offending bit-string $x = 0001$. The value $f(0001)$ must now satisfy
\begin{align}
\begin{split}
    &\dist{f(0001)}{1111}_\beta \leq 1\,, \quad \dist{f(0001)}{1100}_\beta \leq 1\\
    &\dist{f(0001)}{ 0011}_\beta \leq 1\,, \quad \dist{f(0001)}{ 0000}_\beta \leq 1\,.
\end{split}
\end{align}
Unlike \eqref{counterexampleconstraint1}, this set of inequalities does have a solution, for example $f(0001) = 1010$. The construction of the rest of the map $f$ is straightforward and left as an exercise to the reader.

As with the HEI \eqref{eq:MMIplusMMI}, we're thus faced with the strange situation that splitting terms on the RHS leads to the existence of an iCM where one did not exist before. This shows that this notion of contraction map is somehow too rigid. Studying this example will lead us to a more flexible notion that does not care whether we split terms.

Let's focus first on the term $\ent{12}$ on the RHS, which we wrote as $\frac12\ent{12} + \frac12\ent{12}$. Any RHS bit string takes the form $00\bar y$, $11\bar y$, $10\bar y$, or $01\bar y$, where $\bar y\in\{0,1\}^2$ is a bit-string for the remaining terms on the RHS. Define the map $g:\{0,1\}^4\to\{0,1\}^4$ that takes $01\bar y$ to $10\bar y$ (for all $\bar y$) and acts as the identity on every other bit-string. Since this acts to align more RHS terms, $g$ is itself contractive. It also acts as the identity on all RHS occurrence vectors. Therefore, given an iCM $f$, the composition $f':=g\circ f$ is also an iCM. It follows that, without loss of generality, we can restrict attention to iCMs that have as images only bit strings of the form $00\bar y$, $11\bar y$, and $10\bar y$, but never $01\bar y$. This makes finding an iCM easier, since it eliminates the possibility of a pair of target vectors taking the form $01\bar y$, $10\bar y'$, with distance $1+\dist{\bar y}{\bar y'}_{\bar\beta}$, in favor of the pair $10\bar y$, $10\bar y'$, with distance just $\dist{\bar y}{\bar y'}_{\bar\beta}$ (where $\bar\beta=(\frac12,\frac12)$).

Having dispensed with image vectors of the form $01\bar y$, the remaining ones $00\bar y$, $10\bar y$, $11\bar y$ effectively form a linear chain, with $10\bar y$ halfway between the other two. Therefore, we can map them isometrically to $0\bar y$, $\frac12\bar y$, $1\bar y$ respectively, where we measure the distances using a weighted $\ell^1$ norm with weights $(1,\frac12,\frac12)$ (the last two entries corresponding to $\bar y$). At the level of the inequality, this means we are writing $\ent{12}$ rather than $\frac12\ent{12}+\frac12\ent{12}$.

\begin{table}[htbp]
\centering \[
\begin{array}{cccc||cc}
 S(1) & S(2) & S(3) & S(123) &S(12) & S(13) \\
\hline
0 & 0 & 0 & 0 & 0 & 0 \\
0 & 0 & 0 & 1 & \frac{1}{2} & \frac{1}{2} \\
0 & 0 & 1 & 0 & 0 & 0 \\
0 & 0 & 1 & 1 & 0 & 1 \\
0 & 1 & 0 & 0 & 0 & 0 \\
0 & 1 & 0 & 1 & 1 & 0 \\
0 & 1 & 1 & 0 & 0 & 0 \\
0 & 1 & 1 & 1 & 0 & 0 \\
\end{array}
\qquad\qquad
\begin{array}{cccc||cc}
 S(1) & S(2) & S(3) & S(123) &S(12) & S(13) \\
\hline
1 & 0 & 0 & 0 & 0 & 1 \\
1 & 0 & 0 & 1 & 1 & 1 \\
1 & 0 & 1 & 0 & 0 & 0 \\
1 & 0 & 1 & 1 & 0 & 1 \\
1 & 1 & 0 & 0 & 0 & 0 \\
1 & 1 & 0 & 1 & 1 & 0 \\
1 & 1 & 1 & 0 & 0 & 0 \\
1 & 1 & 1 & 1 & 0 & 0
\end{array}
\]
\caption{\label{tab:fracCM}
Contraction map with fractional image vectors for the inequality \eqref{splitright}.}
\end{table}

We can do the same for the terms $\frac12\ent{13} + \frac12\ent{13}$, writing them as $\ent{13}$, so that the image vectors are now 2-strings in $\{0,\frac12,1\}^2$. The reader can check that the  map $f:\{0,1\}^4\to\{0,\frac12,1\}^2$ shown in table \ref{tab:fracCM} obeys both the boundary conditions and the contractive property with respect to an \emph{unweighted} $\ell^1$ norm. To reiterate, this new contraction map with fractional image vectors can be ``unwrapped'' into an iCM for the inequality \eqref{splitright} by replacing, in each image vector, 0 by 00, $\frac12$ by $10$, and 1 by $11$.

\section{Fractional contraction maps}
\label{sec:fCM}

Let us now generalize the story from the previous section. Given an entropy inequality, we define a \emph{fractional contraction map} (fCM) as a map $f:\{0,1\}^{\mL}\to[0,1]_{\mathbb{Q}}^{\mR}$ obeying \eqref{CMdef}, \eqref{CMdef2}, where $[0,1]_{\mathbb{Q}}$ is the set of rationals between 0 and 1. Stepping back through the above logic for the inequality \eqref{counterexample}, we see by theorem \ref{thm:iCM} that the existence of an fCM implies the inequality is an HEI:

\begin{lemma}\label{thm:fCM}
An entropy inequality admitting an fCM is an HEI.
\end{lemma}
\begin{proof}
Let $f$ be an fCM, and let $M$ be the least common multiple of the denominators in the rational numbers appearing in its image vectors. Then we can replace the codomain of $f$ with $\{0,1/M,\ldots,1\}^{\mR}$. Split every term on the RHS into $M$ copies, each with coefficient $1/M$ times that in the original inequality. Define a map $g:\{0,1/M,\ldots,1\}^{\mR}\to\{0,1\}^{M\mR}$ that, given a vector $y$, replaces each component $y_n=k/M$ with a series of $k$ 1s followed by $(M-k)$ 0s. This map takes each RHS occurrence vector of the original inequality to the corresponding RHS occurrence vector of the new inequality, and is an isometry with respect to the respective weighted distances on its domain and codomain. Therefore, $g\circ f$ is an iCM for the new inequality. Since it admits an iCM, by theorem \ref{thm:iCM} the inequality is an HEI.
\end{proof}

It is also illuminating to prove lemma \ref{thm:fCM} directly, following the proof of theorem \ref{thm:iCM}. The key point is that the minimization problem \eqref{Sdef} for the min cut function $\mathsf{S}$ can be relaxed to allow the function $\phi$ to take fractional values. Defining
\be
\Phi_X^{\mathbb{Q}}:=\left\{\phi:V\to[0,1]_{\mathbb{Q}}\left|\forall i\in[\N+1]\,,\,\phi(A_i)=\chi_X^i\right\}\right.,
\ee
and keeping the definition \eqref{Wdef} of the total weight unchanged, we have, similar to \eqref{Sdef},
\be\label{SdefQ}
\ent{X}=\min_{\phi\in\Phi_X^{\mathbb{Q}}}W[\phi]\,.
\ee
One difference between \eqref{Sdef} and \eqref{SdefQ} is that the former is essentially the definition of $\mathsf{S}$, whereas the latter is a theorem, which can be proved by writing the right-hand side as a sum over the level sets of $\phi$, thereby bounding the minimum below by $\ent{X}$. For a function $\phi\in\Phi_X$, each vertex is either in (if $\phi(v)=1$) or out (if $\phi(v)=0$) a candidate cut, and an edge $\ev{v_1v_2}$ is on its boundary if $\phi(v_1)\neq\phi(v_2)$. On the other hand, the relaxed function set $\Phi^{\mathbb{Q}}_X$ allows vertices to be ``partially'' in a cut, and edges to be ``partially'' on a boundary. A function $\phi\in\Phi_X^{\mathbb{Q}}$ thus represents a (rational) convex combination of nested cuts for $X$. The proof of lemma \ref{thm:fCM} is then identical to the one given for theorem \ref{thm:iCM} in subsection \ref{sec:inequalities}, with the exception that now $\tilde\phi:V\to[0,1]_{\mathbb{Q}}^{\mR}$ and $\tilde\phi_n\in\Phi_{Y_n}^{\mathbb{Q}}$.

% Figure ~ ~ ~ ~ ~ ~ ~ ~ ~ ~ ~ ~
\begin{figure}[htbp] 
\begin{center}
\centering
\tikzset{
  bdy arc/.style 2 args={start angle=#1, end angle=#2, radius=\rAdS},
  bulk arc/.style 2 args={start angle=#2+90, end angle=#1+270,
                          radius={\rAdS*tan((#2-#1)/2)}},
}

\newcommand{\regionpoints}[3]{%
  \pgfmathsetmacro{\rpmid}{(#2+#3)/2}%                 angle of the region's middle
  \pgfmathsetmacro{\rpdeep}{\rAdS*tan(45-(#3-#2)/4)}%  distance from O to the bulk arc
  \coordinate (#1-deep) at ($(O)+(\rpmid:\rpdeep)$);
  \coordinate (#1-in)   at ($(O)+(\rpmid:{0.5*(\rAdS+\rpdeep)})$);
  \coordinate (#1-out)  at ($(O)+(\rpmid:\rlab)$);
}

\begin{tikzpicture}[
  line cap=round, line join=round,
  bdyreg/.style={semithick},
  RT/.style={},
  Gedge/.style={edgecol, thick},
  Alabel/.style={font=\small},   % the A_i labels
  bits/.style={font=\tiny},      % the bit strings
]

  % ---- colors -------------------------------------------------
  \colorlet{Acol}{red!95!black}
  \colorlet{Bcol}{orange!90}
  \colorlet{Ccol}{purple!70!black}% 
  \colorlet{edgecol}{brown!60!black}
  \colorlet{Ocol}{purple!55!gray}
  \colorlet{shadecol}{gray}
  \colorlet{RTlight}{blue!70!cyan!50!white}  % light blue
  \colorlet{RTdark}{blue!90!black}     % dark blue

  % ---- sizes ---------------------------------------------------
  \pgfmathsetmacro{\rAdS}{2.5}        % radius of the boundary circle (in cm)
  \pgfmathsetmacro{\rlab}{1.15*\rAdS}  % distance of the A_i labels from O

  % ---- where one region ends and the next begins ---------------
  \pgfmathsetmacro{\tA}{20}       % A_3 | A_4
  \pgfmathsetmacro{\sA}{60}       %   A_4 | small A_1
  \pgfmathsetmacro{\sB}{100}      %   small A_1 | A_4
  \pgfmathsetmacro{\tB}{170}      % A_4 | A_2          
  \pgfmathsetmacro{\tD}{290}      % A_2 | A_3
  \pgfmathsetmacro{\tE}{\tA+360}  % A_3 | A_4 again, one full turn later

  % ---- named points --------------------------------------------------------
  \coordinate (O) at (0, 0);
  \regionpoints{A4}{\tA}{\tB}    % all of A_4 (including the small A_1 piece)
  \regionpoints{A2}{\tB}{\tD}   
  \regionpoints{A3}{\tD}{\tE}
  \regionpoints{A1s}{\sA}{\sB}   % the small A_1 piece
  \regionpoints{A4a}{\tA}{\sA}   % the two leftover pieces of A_4
  \regionpoints{A4b}{\sB}{\tB}   %   (only used to place their A_4 labels)
  \coordinate (ctr) at (${1/3}*(A2-deep) + {1/3}*(A3-deep) + {1/3}*(A4-deep)$);
  \coordinate (zero) at ($(A4-deep)!0.5!(A1s-deep)$);

  % ---- boundary circle and shaded regions (painted first = underneath) -----
  \draw[thin] (O) circle[radius=\rAdS];
  \fill[fill=shadecol!40, fill opacity=0.7] (\tB:\rAdS) arc[bdy arc={\tB}{\tD}] arc[bulk arc={\tB}{\tD}] -- cycle;  % A_2 
  \fill[fill=shadecol!40, fill opacity=0.7] (\sA:\rAdS) arc[bdy arc={\sA}{\sB}] arc[bulk arc={\sA}{\sB}] -- cycle;  % small A_1
  \fill[fill=shadecol!10] (\tE:\rAdS)
    arc[bulk arc={\tD}{\tE}]    % A_3:  \tE -> \tD
    arc[bulk arc={\tB}{\tD}]    % A_2:  \tD -> \tB
    arc[bulk arc={\tA}{\tB}]    % A_4:  \tB -> \tA
    -- cycle;

  % ---- boundary regions ----------------------------------------
  \draw[bdyreg, Bcol!90!gray, thick] (\tB:\rAdS) arc[bdy arc={\tB}{\tD}];  % A_2 
  \draw[bdyreg, Ccol!65, thick]      (\tD:\rAdS) arc[bdy arc={\tD}{\tE}];  % A_3
  \draw[bdyreg, Acol, thick]         (\sA:\rAdS) arc[bdy arc={\sA}{\sB}];  % small A_1

  % ---- RT surfaces ---------------------------------------
  \draw[RT, RTlight, very thick,dashed] (\tB:\rAdS) arc[bulk arc={\tA}{\tB}];  % A_4:        green  | white
  \draw[RT, RTlight, very thick,dashed] (\tD:\rAdS) arc[bulk arc={\tB}{\tD}];  % A_2:        purple | green
  \draw[RT, RTlight, very thick,dashed] (\tE:\rAdS) arc[bulk arc={\tD}{\tE}];  % A_3:        green  | white
  \draw[RT, RTdark,  very thick] (\sB:\rAdS) arc[bulk arc={\sA}{\sB}];  % small A_1:  purple | white

  % ---- labels ---------------------------------------------------------------
  \node[Alabel, Bcol!70!black] at (A2-out)  {$A_2$};
  \node[Alabel, Ccol!70!black] at (A3-out)  {$A_3$};
  \node[Alabel, Acol!70!black] at (A1s-out) {$A_1$};
  \node[Alabel, Ocol!70!black] at (A4a-out) {$A_4$};
  \node[Alabel, Ocol!70!black] at (A4b-out) {$A_4$};
  \node[bits] at (A2-in)  {$0101$};
  \node[bits] at (A3-in)  {$0011$};
  \node[bits] at (A1s-in) {$1001$};
  \node[bits] at (ctr)    {$0001$};
  \node[bits] at (zero)   {$0000$};
\end{tikzpicture}  % tikz figure 
\caption{Illustration of the fractional cuts for the fCM shown in table \ref{tab:fracCM}. For esthetic reasons, the illustration is in the holographic setting of the Poincaré disk, rather than the graph language used in the text. The disk is decomposed by the min cut boundaries (RT surfaces) for the LHS terms, into regions labelled by the corresponding bit-strings. According to table \ref{tab:fracCM}, the candidate region for the RHS term $\ent{12}$ consists of the 1001 and 0101 regions (dark shaded) plus $\frac12$ of the 0001 region (light shaded). (The 1101 region does not appear because the $A_1$ and $A_2$ min cuts don't overlap.) The candidate surface is correspondingly fractional, with the parts in dark blue (solid) contributing with weight 1 and the parts in light blue (dashed) contributing with weight $\frac12$.
}
\label{fig:PD}
\end{center}
\end{figure}
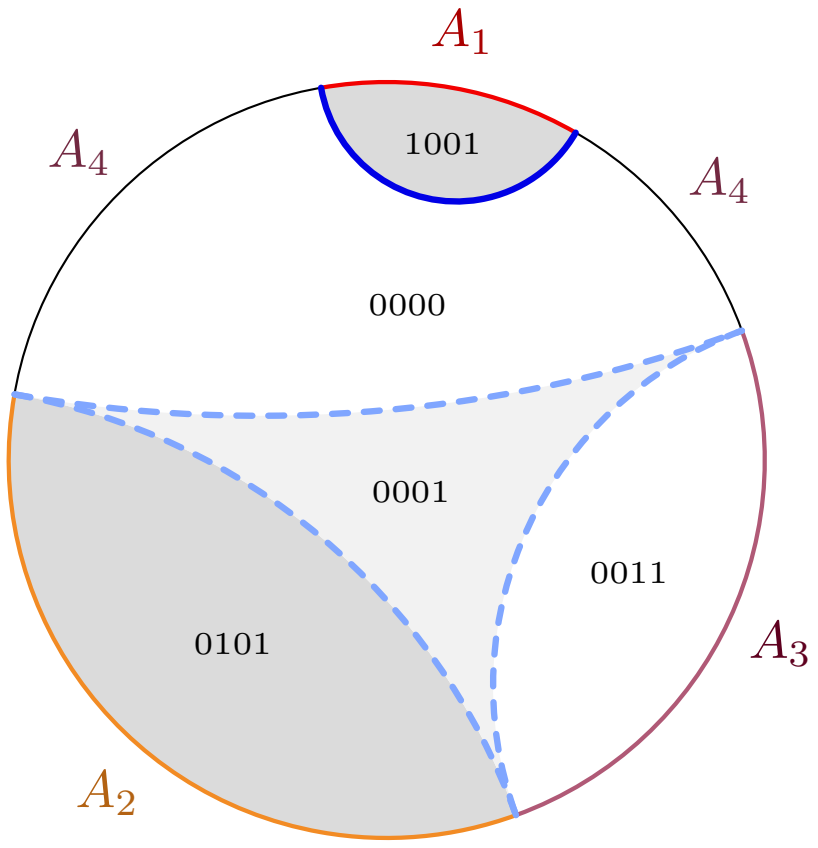 
% ---

For a concrete example, let us recall the fCM shown in table \ref{tab:fracCM} for the inequality \eqref{counterexample}. We'll denote by $C_X$ the min cut for $X$. For clarity we'll also assume that $C_1,C_2,C_3$, the min cuts for the terminals $A_1,A_2,A_3$ respectively, are all disjoint and contained in $C_{123}$.\footnote{\label{foot:nesting}This necessarily holds (by so-called ``entanglement wedge nesting'') when the min cuts are unique. When there are degenerate min cuts, there exists one that is contained in all the others --- the ``minimal min cut''. (This follows from the fact that the intersection of any two min cuts for the same terminal set is itself a min cut, hence the intersection of all the min cuts is a min cut.) With this choice, again $C_1,C_2,C_3$ are disjoint and contained in $C_{123}$.} The first column on the right side of the table shows that the function $\tilde\phi_1$, representing the candidate homology region for the first RHS term $\ent{12}$, equals 1 on $C_1$ and $C_2$ and $\frac12$ on $C_{123}\setminus (C_1\cup C_2\cup C_3)$. Now define $\tilde C_{12}:=C_1\cup C_2$ and $\tilde C_{12}':=C_{123}\setminus C_3$. Both $\tilde C_{12}$ and $\tilde C_{12}'$ are cuts for $A_1A_2$. According to the fCM of table \ref{tab:fracCM}, the candidate cut for this term is a convex combination of these two cuts, formally $\frac12\tilde C_{12}+\frac12\tilde C_{12}'$, with weight $\frac12W(\tilde C_{12})+\frac12W(\tilde C_{12}')$. Note that these two cuts may share some boundary edges, for example an edge connecting a vertex $v_1\in C_1$ and a vertex $v_2\notin C_{123}$; its weight $w(\ev{v_1v_2})$ then contributes with \sout{total} coefficient 1 to the total weight. See \cref{fig:PD} for an illustration of these fractional cuts.

Fractional contraction maps allow us to freely merge and split terms, as long as the coefficients $\alpha_n$, $\beta_n$ are rational. For example, let $f$ be an fCM for an inequality where the first two RHS terms are the same, $Y_1=Y_2$, with coefficients $\beta_1,\beta_2$. We can define a map $h_{\rm R}:[0,1]_{\mathbb{Q}}^{\mR}\to[0,1]_{\mathbb{Q}}^{\mR-1}$ that, for any vector $y\in[0,1]_{\mathbb{Q}}^{\mR}$, combines the first two components $y_1,y_2$ by a weighted average, leaving the other $\mR-2$ components $\bar y$ unchanged:
\be
h_{\rm R}:(y_1,y_2,\bar y)\mapsto(\tilde y_1,\bar y)\,,\qquad
\tilde y_1=\frac{\beta_1y_1+\beta_2y_2}{\beta_1+\beta_2}\,.
\ee
($h_{\rm R}$ is a left-inverse for the repeating map $g_{\rm R}$ defined in subsection \ref{sec:ops} that allowed us to split RHS terms, in the sense that $h_{\rm R}\circ g_{\rm R}$ is the identity.) Then the map $\tilde f:=h_{\rm R}\circ f$ is a contraction map for the inequality written with the first two terms combined, with coefficient $\tilde\beta_1=\beta_1+\beta_2$. This follows from the fact that $h_{\rm R}$ takes RHS occurrence vectors for the original inequality to occurrence vectors for the new one, together with the fact that it is contractive:
\begin{align}
\dist{(\tilde y_1,\bar y)}{(\tilde y_1',\bar y')}_{\tilde\beta}&=
\tilde\beta_1|\tilde y_1-\tilde y_1'|+\dist{\bar y}{\bar y'}_{\bar\beta}\nonumber \\
&=|\beta_1(y_1-y_1')+\beta_2(y_2-y_2')|+\dist{\bar y}{\bar y'}_{\bar\beta}\nonumber \\
&\le\beta_1|y_1-y_1'|+\beta_2|y_2-y_2'|+\dist{\bar y}{\bar y'}_{\bar\beta} \nonumber \\
&=\dist{(y_1,y_2,\bar y)}{(y_1',y_2',\bar y')}_\beta
\end{align}
(where $\bar\beta$ is the set of coefficients of the remaining $\mR-2$ RHS terms).

A similar map $h_{\rm L}:[0,1]_{\mathbb{Q}}^{\mL}\to[0,1]_{\mathbb{Q}}^{\mL-1}$, with $\alpha_1,\alpha_2$ playing the role of $\beta_1,\beta_2$, gives an fCM $f\circ h_{\rm L}$ for an inequality where the first LHS term $\tilde\alpha_1\ent{X_1}$ has been split into two terms, $\alpha_1\ent{X_1}+\alpha_2\ent{X_2}$.

\section{Real contraction maps}
\label{sec:RCM}

From rational image vector components, it is but a short leap to allowing general real components. We therefore define, given an entropy inequality, a \emph{real contraction map} (\RCM) as a map $f:\{0,1\}^{\mL}\to[0,1]^{\mR}$ obeying \eqref{CMdef}, \eqref{CMdef2}. To show that the existence of an {\RCM} guarantees that an entropy inequality is an HEI, we cannot use the argument in the first proof of lemma \ref{thm:fCM}, but we can use the second strategy of adjusting the proof of theorem \ref{thm:iCM}. Defining
\be
\Phi_X^\R:=\left\{\phi:V\to[0,1]\left|\,\forall i\in[\N+1]\,,\,\phi(A_i)=\chi_X^i\right\}\right.,
\ee
and keeping the definition \eqref{Wdef} of the total weight unchanged, we have, similar to \eqref{SdefQ},
\be\label{SdefR}
\ent{X}=\min_{\phi\in\Phi_X^\R}W[\phi]\,.
\ee
Hence we have:
\begin{thm}\label{thm:RCM}
An entropy inequality admitting an {\RCM} is an HEI.
\end{thm}

By the same argument as in the previous section, the existence of an {\RCM} survives merging and splitting terms on both sides of an inequality. In fact, unlike for fCMs, it does so regardless of whether the coefficients $\alpha_n,\beta_n$ in the inequality are rational.

A very useful fact about {\RCM}s is that finding one for a given entropy inequality is a convex program. (In contrast, finding an iCM is an integer programming problem.) Specifically, it is a feasibility-type program, in which one wishes to determine if the feasible set is empty or not. The variables are the images $f(x)$ for all $x\in\{0,1\}^{\mL}$, except the LHS occurrence vectors $x^{(i)}$, whose images are fixed to be the RHS occurrence vectors $y^{(i)}$. Those variables take values in the convex set $[0,1]^{\mR}$. The constraints are
\be
\forall\,x,x'\in\{0,1\}^{\mL}\,,\quad\dist{f(x)}{f(x')}_{\beta}\le\dist{x}{x'}_\alpha\,,
\ee
or equivalently the much smaller set of constraints \eqref{neighboring} applied only to neighboring pairs of bit-strings:
\be\label{neighboring2}
\forall\,n\in[\mL]\,,(x,x')\in P_n\,,\quad
\dist{f(x)}{f(x')}_\beta\le\alpha_n\,.
\ee
Convex programs have many nice properties, several of which we will make use of, and are often easier to solve computationally than integer programs. If desired, this convex program can be written as a linear program, by unwrapping the constraints into linear ones (in the sense that, for a single variable $y$, the convex constraint $|y|-1\le0$ is equivalent to the pair of linear constraints $\pm y-1\le0$).

If all the coefficients $\alpha_n,\beta_n$ are rational, and there exists a feasible point, i.e.\ an {\RCM}, then there exists a rational one, an fCM. Thus, for rational (or, equivalently, integral) entropy inequalities, the notion of {\RCM} is not really more general than the notion of fCM.

One corollary of the fact that finding an rCM is a convex program is the absence of spontaneous symmetry breaking: If a program has a symmetry and is feasible, then it admits a symmetric feasible point. Thus, if an entropy inequality has a symmetry (for example, if it is invariant under exchange of some parties) and admits an {\RCM}, then it admits an {\RCM} that is invariant under that symmetry. This can help in finding a solution, as it reduces the search space. In contrast, it may happen that only asymmetric iCMs exist.

\section{Completeness of real contraction maps}
\label{sec:proof}

In the previous section, it was noted that the problem of determining whether a given entropy inequality admits an {\RCM} defines a convex program. Given a convex program, it is often illuminating to find its Lagrange dual, and this case is no exception. Using the dual, we will be able to obtain the important result that \emph{every HEI admits an {\RCM}}. Thus, working with {\RCM}s, we needn't worry about a replay of the situation with the inequality \eqref{counterexample} that lacked an \emph{integral} contraction map.

The proof proceeds by showing that, if an entropy inequality is \emph{not} an HEI, then there exists a weighted graph that violates it. The proof will be semi-constructive in the following sense. The topological graph will be explicit, and in fact will be nothing more than the Boolean cube $\{0,1\}^{\mL}$, with edges connecting all neighboring pairs of vertices. The weights on these edges will not be given explicitly, but we will provide a convex program (the Lagrange dual of the {\RCM} program) that can be solved to determine them algorithmically.

We develop the proof in the remainder of this section; for ease of reference we first summarize the key result and its consequence:

\begin{thm}\label{thm:completeness}
Every HEI admits an {\RCM}.
\end{thm}

\begin{cor}
Every rational HEI admits an fCM.
\end{cor}

\begin{proof}
The proof is broken into two parts. In the first part, we consider maps from the vertex set of a given graph to a solid hypercube $[0,1]^N$ obeying a slope condition. In the second part, we apply what we learned to the HEI case.

\paragraph{General metric graph:} Let $(V,T,E,d)$ be a metric graph, i.e.\ an (undirected simple) graph $(V,E)$ with a distinguished set $T\subset V$ of terminals labelled $A_i$ ($i=1,\ldots,\N+1$), and
length function $d:E\to\R^+$. Mathematically, a metric graph is the same as a weighted graph, but as we will see the lengths will play a different role than the weights.

Now, let $Y$ be a subset of $T$, and define $Y^c:=T\setminus Y$. We wish to know whether a map $f:V\to[0,1]$ exists with the following properties:
\be\label{conmapdef}
\forall\,i\in[\N+1]\,,\quad f(A_i)=\chi_Y^i\,;\qquad\forall\,\la vv'
\ra\in E\,,\quad|f(v)-f(v')|\le d(\la vv'\ra)\,.
\ee
The last condition can be interpreted as the ``slope'' of $f$ being bounded above by 1 on every edge. The question of whether such a map exists can be written as a convex program of feasibility type:
\begin{align}\label{primal1}
&\text{Minimize 0 over $f(v)\in [0,1]$ ($v\in V\setminus T$)}\\
&\qquad\text{subject to:}\quad
\forall\,\la vv'\ra\in E\,,\quad |f(v)-f(v')|\le d(\la vv'\ra)\,, \quad\text{with } f(A_i)=\chi_Y^i\,\,(i\in[\N+1])\,.\nonumber
\end{align}
If the program is feasible, the solution is 0; if not, it is $+\infty$.

We can dualize the program \eqref{primal1} by introducing a Lagrange multiplier $\lambda:E\to[0,+\infty)$ for the constraint. The Lagrangian is
\begin{align}
L(f,\lambda)&=0+\sum_{\la vv'\ra\in E}\lambda(\la vv'\ra)\left(|f(v)-f(v')|-d(\la vv'\ra)\right) \nonumber\\
&=\sum_{\la vv'\ra\in E}\lambda(\la vv'\ra)\,|f(v)-f(v')|-\sum_{e\in E}\lambda(e)d(e)\,.\label{Lagrangian}
\end{align}
We now minimize the Lagrangian with respect to the primal variables $f(v)\in[0,1]$ ($v\in V\setminus T$). Only the first term in \eqref{Lagrangian} depends on those variables. Minimizing that term gives precisely the min cut for $Y$ on the weighted graph $(V,E,\lambda)$ with weights $\lambda(e)$, as in \eqref{SdefR}; to make the dependence on $\lambda$ explicit, we call this value $\mathsf{S}_\lambda(Y)$. Note that $\mathsf{S}_\lambda(Y)$ is a concave functional of $\lambda$, since it is defined by minimizing over a set of linear functionals (the total weight of each cut). The dual program is thus the following:
\be\label{dual1}
\text{Maximize}\quad \mathsf{S}_\lambda(Y)-\sum_{e\in E}d(e)\lambda(e)\quad\text{over $\lambda:E\to[0,\infty)$}
\ee
(with no explicit constraints).

The dual optimal value is either 0 or $+\infty$: If there exists a weight function $\lambda$ such that
\be\label{lambdacond}
\sum_{e\in E}d(e)\lambda(e)<\mathsf{S}_\lambda(Y)\,,
\ee
then by multiplying $\lambda$ by a constant we can make the objective arbitrarily large; on the other hand, if there does not exist such a $\lambda$, then the largest we can make the objective is 0, by setting $\lambda=0$. Slater's condition is guaranteed by the fact that the primal program \eqref{primal1} is equivalent to a linear program, or by the fact that the dual \eqref{dual1} has no explicit constraints. Therefore strong duality holds, in other words the primal and dual programs have equal optimal values. We thus have a dichotomy: either the optimal value is 0, in which case there is a function $f$ on the vertices obeying \eqref{conmapdef}; or it is $+\infty$, in which case there is a function $\lambda$ on the edges obeying \eqref{lambdacond}.\footnote{This simple problem is actually easily solved directly, the dichotomy between \eqref{conmapdef} and \eqref{lambdacond} being decided by the minimal distance $d(Y,Y^c)$ between points in $Y$ and points in $Y^c$. If $d(Y,Y^c)\ge1$, the following is an example of a contraction map:
\be\label{eq:contraction-example}
f(v)=\frac{d(v,Y^c)}{d(v,Y)+d(v,Y^c)}\,.
\ee
On the other hand, if $d(Y,Y^c)<1$, then an example of a weight function solving \eqref{lambdacond} is provided by choosing a minimal-length path $P$ connecting $Y$ and $Y^c$ and setting $\lambda(e)=1$ for $e\in P$ and $\lambda(e)=0$ for $e\notin P$. We do not know of a simple generalization of this condition for the generalized $N>1$ problem below.}

Now let us generalize the above story. Keeping the same metric network $(V,T,E,d)$, but adding a positive integer $N$ and set of positive numbers $\beta_1,\ldots,\beta_N$, we now consider multiple subsets $Y_n\subseteq T$, $n\in[N]$, and ask whether there exists a map $f:V\to[0,1]^N$ with the following properties:
\be\label{primalN}
\forall\,n\in[N]\,,i\in[\N+1]\,,\quad f(A_i)_n=\chi_{Y_n}^i\,;\qquad
\forall\,\la vv'\ra\in E\,,\quad\dist{f(v)}{f(v')}_\beta\le d(\la vv'\ra)\,.
\ee
A straightforward generalization of the above Lagrangian duality shows that the corresponding dichotomous condition is the existence of a function $\lambda:E\to[0,\infty)$ such that
\be\label{dualcond}
\sum_{e\in E} d(e)\lambda(e)<\sum_{n=1}^N\beta_n\mathsf{S}_\lambda(Y_n)\,.
\ee

\paragraph{Application to entropy inequalities:} We now apply the dichotomy found above to our entropy inequality \eqref{example}. We will assume that the LHS occurrence vectors $x^{(i)}$ are distinct. This assumption is without loss of generality: Suppose $x^{(i)}=x^{(i')}$. Then also $y^{(i)}=y^{(i')}$, or the inequality is falsified by a graph with a single edge connecting $A_i$ and $A_{i'}$ (i.e.\ a Bell pair shared by $A_i$ and $A_{i'}$). Since $A_i$ and $A_{i'}$ appear together in every term on both sides of the inequality, they can be treated as a single party; in particular, a contraction map for the inequality where they are treated as a single party also serves as one for the original inequality.

We start by constructing the metric graph $(V,T,E,d)$ out of the LHS data, as follows:\footnote{A conceptually useful picture is to stretch the LHS hypercube $\{0,1\}^{\mL}$ in each direction $n$ by a factor $\alpha_n$, so we have $Q_{\rm L}:=\prod_{n=1}^{\mL}\{0,\alpha_n\}$. Then the distances between neighboring edges in \eqref{metricgraph2} are simply Euclidean distances. If we similarly stretch the RHS solid hypercube $[0,1]^{\mR}$ by the factors $\beta_n$, so we have $Q_{\rm R}:=\prod_{n=1}^{\mR}[0,\beta_n]$, then an {\RCM} can be written as a map from $Q_{\rm L}$ to $Q_{\rm R}$, and the contractive property becomes the condition that the derivative along every edge of $Q_{\rm L}$ has \emph{unweighted} $\ell^1$ norm $\le1$.}
\be\label{metricgraph1}
V=\{0,1\}^{\mL}\,,\qquad
A_i=x^{(i)}\,,\qquad
E=\bigcup_{n\in[\mL]}P_n\
\ee
\be\label{metricgraph2}
d(\ev{xx'})=\alpha_n\text{ for }\ev{xx'}\in P_n\,,
\ee
where $P_n$ is the set of bit string pairs which differ only on the $n$th entry (cf.\ \eqref{eq:Pn}), now considered as a set of edges. Finally, we set $N=\mR$. With these identifications, the conditions \eqref{primalN} are precisely the conditions defining an {\RCM}.

We now look at the dichotomous inequality \eqref{dualcond}, and try to relate the quantities on its two sides to the LHS and RHS of our entropy inequality. For a given weight function $\lambda$, the right-hand side of \eqref{dualcond} is simply the RHS of the entropy inequality evaluated on the weighted graph $(V,T,E,\lambda)$. Meanwhile, for any $n\in[\mL]$, we define $C_n=\{x\in\{0,1\}^{\mL}|x_n=1\}$. $C_n$ includes the occurrence vectors $x^{(i)}$ for $i\in X_n$ and excludes those for $i\notin X_n$, so it is a cut for $X_n$. Its boundary is $\partial C_n=P_n$, so its weight is $W(C_n)=\sum_{e\in P_n}\lambda(e)$, thereby upper-bounding the min cut: $\mathsf{S}_\lambda(X_n)\le \sum_{e\in P_n}\lambda(e)$. Every edge appearing in this sum has distance $d(e)=\alpha_n$, so $\alpha_n\mathsf{S}_\lambda(X_n)\le \sum_{e\in P_n}d(e)\lambda(e)$. Summing over $n$ covers each edge of the graph exactly once, so
\be\label{LHSupper}
\sum_{n=1}^{\mL}\alpha_n \mathsf{S}_\lambda(X_n) \le \sum_{e\in E}d(e)\lambda(e)\,.
\ee
Thus, \eqref{dualcond} implies LHS $<$ RHS, a violation of the entropy inequality.

To summarize: If an {\RCM} does not exist, then there exists a weight function $\lambda$ on the graph \eqref{metricgraph1} such that the inequality is violated.
\end{proof}

Notice that the proof method in some sense goes oppositely to how we prove that the \emph{existence} of a contraction map implies the validity of an inequality: there, we take the min cuts for the LHS and rearrange them to find candidate cuts for the RHS, upper-bounding it and thereby showing that the inequality is obeyed; here, we take the min cuts for the RHS and rearrange them to find candidate cuts for the LHS, upper-bounding it and thereby showing that the inequality is violated.

\subsection{Constructing violating graphs for non-HEIs}

The proof of theorem \ref{thm:completeness} provides an algorithmic way to construct a weighted graph that violates any given non-holographic entropy inequality. The topology and terminal set are the ones specified in \eqref{metricgraph1}, i.e.\ the Boolean cube $\{0,1\}^{\mL}$ with terminals given by the LHS occurrence vectors and edges given by the edges of the cube. The weights $\lambda(e)$ can be found by solving the inequality \eqref{dualcond}, with coefficients $d(e)$ set by \eqref{metricgraph2}. The key simplification here compared to directly solving the inequality LHS $<$ RHS (where LHS, RHS are the two sides of the original inequality \eqref{example}) is that the left-hand side of \eqref{dualcond} is linear in $\lambda$, whereas LHS is usually strictly concave (since $\mathsf{S}_\lambda(X_n)$ is usually strictly concave in $\lambda$). This means that finding a solution is a convex program, which can be solved by standard algorithms. Furthermore, if the coefficients $\alpha_n,\beta_n$ appearing in the inequality are rational, then there exists a rational solution, hence a violating graph with rational weights.

To exemplify the method, consider the following simple non-holographic inequality:
\begin{equation}\label{eq:violating}
     \ent{12} + \ent{13} \ge  \ent{1} + \ent{2} \,.
\end{equation}
Of course, it is easy to come up with a violating graph to this inequality, for example a graph with a single edge connecting $A_1$ and $A_2$. Let us see how we can arrive at a counterexample following the above algorithm.

% Figure ~ ~ ~ ~ ~ ~ ~ ~ ~ ~ ~ ~
\begin{figure}[htbp] 
\begin{center}
\centering
\begin{tikzpicture}[
  line cap=round, line join=round,
  Tvert/.style={magenta!70!black},
]
  \coordinate (A) at (-1, -1);
  \coordinate (B) at (1, -1);
  \coordinate (C) at (1, 1);
  \coordinate (D) at (-1, 1);
  \coordinate (AB) at ($(A)!0.5!(B)$);
  \coordinate (BC) at ($(C)!0.5!(B)$);
  \coordinate (CD) at ($(C)!0.5!(D)$);
  \coordinate (AD) at ($(A)!0.5!(D)$);

  \draw[semithick] (A) -- (B) -- (C) -- (D) -- cycle;
  \fill[Tvert] (A) circle[radius=1.5pt];
  \fill[Tvert] (B) circle[radius=1.5pt];
  \fill[Tvert] (C) circle[radius=1.5pt];
  \fill[Tvert] (D) circle[radius=1.5pt];
  \node[below left, font=\tiny] at (A) {$A_4=00$};
  \node[below right, font=\tiny] at (B) {$A_3=01$};
  \node[above right, font=\tiny] at (C) {$A_1=11$};
  \node[above left, font=\tiny] at (D) {$A_2=10$};
  \node[left, font=\footnotesize] at (AD) {$P_1$};
  \node[right, font=\footnotesize] at (BC) {$P_1$};
  \node[below, font=\footnotesize] at (AB) {$P_2$};
  \node[above, font=\footnotesize] at (CD) {$P_2$};
\end{tikzpicture}

\caption{Graph derived from the inequality \eqref{eq:violating}.
}
\label{fig:square}
\end{center}
\end{figure}
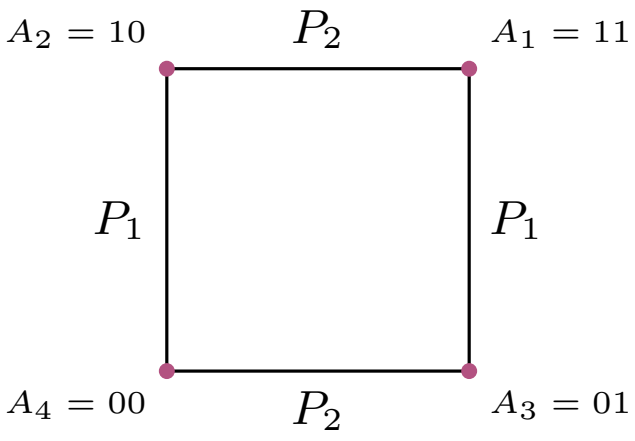 
% ---

Since $\mL=2$, we have only 4 vertices, $V=\{00,01,10,11\}$, which correspond respectively to the terminals $A_4$ (which for $\N=3$ plays the role of the purifier), $A_3$, $A_2$, and $A_1$.  Thus the graph contains no internal (non-terminal) vertices. (This will not be true in more complicated cases, of course.) There are four edges, partitioned as $E=P_1 \cup P_2$ where $P_1 = \{\ev{13},\ev{24} \}$ and $P_2 = \{ \ev{12},\ev{34} \}$ (where we abbreviate $A_1$ by 1, etc.).  These form the square shown in figure \ref{fig:square}. Since the graph contains no internal vertices, any terminal set admits a unique cut, consisting simply of itself, so the min cut function is trivial to compute. In particular, the right-hand side of \eqref{eq:violating}, and hence of \eqref{dualcond}, is given by
\be
\mathsf{S}_\lambda(1)+\mathsf{S}_\lambda(2) = 2\lambda(\ev{12})+\lambda(\ev{13})+\lambda(\ev{24})\,.
\ee
Meanwhile, the left-hand side of \eqref{dualcond} is
\be
\lambda(\ev{12})+\lambda(\ev{13})+\lambda(\ev{34})+\lambda(\ev{24})\,.
\ee
So \eqref{dualcond} is equivalent to
\be
\lambda(\ev{34}) <\lambda(\ev{12})\,.
\ee
The counterexample graph mentioned above is recovered by setting $\lambda(\ev{13})=\lambda(\ev{24})=\lambda(\ev{34})=0$ and $\lambda(\ev{12})>0$.

\section{Realizable versus full contraction maps}
\label{sec:realizable}

So far, we have assumed that a contraction map for a given HEI is defined on all bit-strings of the Boolean cube $\{0,1\}^{\mL}$. However, as we will now review, it is possible to get away with just a subset of the cube \cite{Avis:2021xnz,Grimaldi:2026lbq}.

In the proof of theorem \ref{thm:iCM} (which was recycled for lemma \ref{thm:fCM} and theorem \ref{thm:RCM}), we defined the map $\hat\phi_n:V\to\{0,1\}$ as any min cut for the LHS term $X_n$; together, these defined the map $\hat\phi:V\to\{0,1\}^{\mL}$. In the case of degenerate min cuts, let us specify that $\hat\phi_n$ is the \emph{minimal} min cut, as defined in footnote \ref{foot:nesting}. This implies that the image of $\hat\phi$ is just a subset of the Boolean cube, consisting of so-called \emph{realizable} bit-strings. For example, if an inequality has disjoint regions $1$ and $2$ on the LHS, it is impossible for a vertex $v$ to be simultaneously inside both min cuts, and hence for the corresponding components of the bit-string $\hat\phi(v)$ to both equal 1. More generally, a bit-string $x$ is non-realizable if any of the following happens:
\begin{enumerate}
    \item \textbf{Disjoint regions:} $x_n = 1$ and $x_{n'} = 1$ for disjoint regions $X_n \cap X_{n'} = \emptyset$.
    \item \textbf{Strictly nested regions:} $x_n = 1$ and $x_{n'} = 0$ for nested regions $X_n \subset X_{n'}$.
    \item \textbf{Equal regions:} $x_n \neq x_{n'}$ for equal regions $X_n = X_{n'}$.
\end{enumerate}
Let $R\subseteq\{0,1\}^{\mL}$ be the set of realizable bit-strings.

Only realizable bit-strings occur in the image of $\hat\phi$, so a contraction map defined only on $R$, which we call a \emph{realizable} contraction map, suffices to prove that a given entropy inequality is an HEI:
\begin{thm}\label{thm:realizable}
An entropy inequality admitting a realizable {\RCM} is an HEI.
\end{thm}
\noindent Realizable versions of theorem \ref{thm:iCM} and lemma \ref{thm:fCM} follow as corollaries of theorem \ref{thm:realizable}.

In this section, we will use ``full contraction map'' to mean the usual kind, defined on the full Boolean cube, to distinguish them from realizable contraction maps. By theorems \ref{thm:realizable} and \ref{thm:completeness}, an entropy inequality that admits a realizable {\RCM} also admits a full one. We will now prove a stronger statement, namely that a full one exists that matches the realizable one on $R$, under the asumption that the HEI is in unit form.\footnote{Recall that any rational HEI can be written in unit form.  Since a non-rational HEI can be approximated arbitrarily well by a rational one, the unit form assumption does not pose any extra restriction of physical relevance.}

\begin{thm}\label{thm:realizable-to-full}
Given an HEI in unit form, any realizable {\RCM} may be extended to a full {\RCM}.
\end{thm}
The proof, which provides an algorithm for the extension, will show that the same statement applies to fCMs. We do not know if a realizable iCM can similarly always be extended to a full one. (This question was posed in \cite{Grimaldi:2026lbq}.)

\begin{figure}
\centering
\begin{tikzpicture}[node distance = 1.75cm]

\node(A){
\begin{tabular}{ccc}
 S(1) & S(2) & S(123) \\
\hline
0 & 0 & 0 \\
0 & 0 & 1 \\
0 & \cellcolor{blue!40}  1 & \cellcolor{blue!40}  0 \\
\cellcolor{blue!40} 1 & 0 & \cellcolor{blue!40} 0  \\
0 & 1 & 1  \\
1 & 0 & 1  \\
\cellcolor{violet!50} 1 & \cellcolor{violet!50} 1 & \cellcolor{blue!40} 0  \\
\cellcolor{red!50} 1 & \cellcolor{red!50} 1 & 1 \\
\end{tabular}
};

\node(B)[right=of A]{
\begin{tabular}{ccc}
 S(1) & S(2) & S(123) \\
\hline
0 & 0 & 0 \\
0 & 0 & 1 \\
0 & \cellcolor{blue!40}  1 & \cellcolor{blue!40}  0 \\
\cellcolor{blue!40} 1 & 0 & \cellcolor{blue!40} 0  \\
0 & 1 & 1  \\
1 & 0 & 1  \\
0 & 0 & 0  \\
0 & 0 & 1 \\
\end{tabular}
};

\node(C)[right=of B]{
\begin{tabular}{ccc}
 S(1) & S(2) & S(123) \\
\hline
0 & 0 & 0 \\
0 & 0 & 1 \\
0 & 0 & 1 \\
0 & 0 & 1  \\
0 & 1 & 1  \\
1 & 0 & 1  \\
0 & 0 & 0  \\
0 & 0 & 1 \\
\end{tabular}
};

\draw[->, thick] (A.east) -- node[above] {$\mathscr{O}_{\text{D}}$} (B.west);
\draw[->, thick] (B.east) -- node[above] {$\mathscr{O}_{\text{SN}}$} (C.west);

\end{tikzpicture}
\caption{Simpe example showing how the action of the maps $\mathscr{O}_{\text{D}}$ and $\mathscr{O}_{\text{SN}}$ from Theorem \ref{thm:realizable-to-full} fix the Boolean cube $\{0,1\}^3$ from unrealizable bit-strings for an inequality with LHS regions $1$, $2$, and $123$. On the left, we list the initial Boolean cube, highlighting in red the unrealizable disjoint pairs and in blue the unrealizable strictly nested pairs. (We also use violet = red + blue for the bit-string (110) because the components $x_1$ and $x_2$ are doubly-unrealizable as disjoint pairs and as strictly nested pairs with $x_{123}$.) The table in the middle is the result of the action of the map $\mathscr{O}_{\text{D}}$, which fixes the two disjoint bit-strings. The remaining strictly nested unrealizable pairs are taken care by the map $\mathscr{O}_{\text{SN}}$, whose action is shown in the final table to the right. The final result is the set of realizable bit-strings, which can be mapped to the RHS according to the known {\RCM} $f$.}
\end{figure}

\begin{proof}
Let $f$ be a realizable {\RCM}. We define the following three maps, the first two from $\{0,1\}^{\mL}$ to itself and the last from $\{0,1\}^{\mL}$ to $[0,1]^{\mR}$.

\paragraph{Operation $\mathscr{O}_{\text{D}}$:} This operation aims at fixing non-realizable bit-strings coming from disjoint regions. For each bit string $x \in \{0,1\}^{\mL}$, list all distinct pairs of disjoint terms and order them in the standard size-lexicographic order for regions. Then, following this order, for a given pair if the corresponding components in the bit string are $(11)$ map them to $(00)$, otherwise leave them as they are. We go through the entire list of disjoint pairs until we are done. Note that performing such operation to a pair can never create a new non-realizable disjoint pair since we are always turning 1s into 0s. (It may create a new non-realizable nested pair, but that's a problem we leave for the next step.) So for each bit string $x$, the sequence of operations terminates to a bit string $x$ free of non-realizable disjoint regions. Furthermore, since each single repair is a contraction, the composition of all repairs remains a contraction.

\paragraph{Operation $\mathscr{O}_{\text{SN}}$:} Once we take care of all disjoint pairs, we seek to fix all non-realizable strictly nested pairs. For every bit string $x$: list all distinct pairs of strictly nested terms and order them in the standard size-lexicographic order for regions. Going through this poset, for any given strictly nested pair, if the corresponding components in the bit string are $(10)$ map them to $(01)$, otherwise leave them as they are. Note that this process takes care of all non-realizable strictly nested pairs since it always moves offending 1s up the poset ladder. Again, each single repair is a contraction, so the composition of all the repairs remains a contraction.

\paragraph{Operation $\hat{f}$:} We reach the final step of the construction, where we define a rule on how to map the resulting bit-strings to the RHS. For bit-strings that are realizable, we simply map them according to the original contraction map $f$:
\begin{equation}
    \hat{f}(x_{\text{realizable}}) = f(x_\text{realizable}).
\end{equation}
However, there may be left non-realizable bit-strings due to disagreeing degenerate regions. We take care of those as folllows. Suppose we have a region with degeneracy $k$. The only realizable states for that degenerate block are $0^k \equiv 00\cdots 0$ or $1^k \equiv 11\cdots1$. Then, for a bit string $(1^r 0^{k-r}, y)$ with $r$ ones and $k-r$ zeros in the $k$-block (grouping all the other components as $y$) we map it as:
\begin{equation}
\hat{f}(1^r 0^{k-r}, y) = \left(1-\frac{r}{k}\right) f(0^k,y) + \frac{r}{k}f(1^k,y).    
\end{equation}
In the more general case where the non-realizable bit string has $\ell$ blocks of disagreeing degenerate terms, with degeneracies $k_1, k_2, \dots, k_\ell$ and with $r_1, r_2, \dots, r_\ell$ ones respectively, we extend the above mapping to
\begin{multline}
\hat{f}(1^{r_1} 0^{k_1-r_1}, 1^{r_2} 0^{k_2-r_2}, \dots, 1^{r_\ell} 0^{k_\ell-r_\ell},y)\\
=
\sum_{(x_1x_2\dots x_\ell) \in \{0,1\}^\ell} \left[\prod_{i = 1}^{\ell} \left(1-\frac{r_i}{k_i}\right)^{1-x_i} \left(\frac{r_i}{k_i}\right)^{x_i}\right]f(x_1^{k_1}x_2^{k_2}x_3^{k_3}\dots x_\ell^{k_\ell},y)   
\end{multline}
where $x_i^{k_i}$ means $x_i$ repeated $k_i$ times.\footnote{Note that the above formula works in the scenario where all of the $\ell$ groups of degenerate terms are mutually overlapping, i.e. none of the $\ell$ groups are either disjoint or strictly nested. But in fact that is the only case one needs to consider as any other scenario is impossible: as an explicit example, if we have A,A,B,B we cannot have both of those groups be disagreeing, like 1010, since that would imply that one non-realizable disjoint pair has not been taken care in step 1, which is a contradiction. A similar contradiction is reached if we had nested groups like A,A,AB,AB with 1010.}

\paragraph{Putting everything together:} We claim that the map $\hat{f} \circ \mathscr{O}_{SN} \circ \mathscr{O}_{D}$ is a full {\RCM}. To show this, notice that after operations $\mathscr{O}_{\text{D}}$ and $\mathscr{O}_{\text{SN}}$ the resulting list of bit strings will be free of non-realizable strictly nested pairs as well as non-realizable disjoint pairs. That's because none of the operations that we performed with $\mathscr{O}_{\text{SN}}$ can create new non-realizable disjoint pairs. To prove this, suppose in fact that $X_1 \subset X_2$ and that we are in the non-realizable (10) scenario; then the operation $\mathscr{O}_{\text{SN}}$ sends it to (01). Now assume that this operation created a non-realizable pair (11) between $X_2$ and $X_3$ that are disjoint; since $X_1\subset X_2$ and $X_2$ and $X_3$ are disjoint,  $X_1$ and $X_3$ are disjoint too, which means that before the first $10\mapsto 01$ operation the pair $X_1 X_3$ would have been in the (11) state, a contradiction with the fact that we took care of all disjoint pairs with operation $\mathscr{O}_{\text{D}}$.

It remains to show that the final mapping $\hat{f}$ is still contracting. For bit-strings $(\mathscr{O}_{\text{SN}} \circ \mathscr{O}_{\text{D}})(x)$ that are realizable, this follows trivially since $\hat{f}$ acts as $f$ and $f$ is contracting. (Recall that we have already shown that $\mathscr{O}_{\text{SN}} \circ \mathscr{O}_{\text{D}}$ is contracting.) So we need to show that $(\hat{f} \circ \mathscr{O}_{\text{SN}} \circ \mathscr{O}_{\text{D}})(x)$ is contracting even for bit-strings $(\mathscr{O}_{\text{SN}} \circ \mathscr{O}_{\text{D}})(x)$ that are non-realizable due to disagreeing degenerate regions.

We prove this for the $\ell = 1$ case. (The general $\ell > 1$ case is a straightforward but unilluminating generalization and we leave it as an exercise to the reader.) To show that it is a contraction, it suffices to check it for neighboring bit strings. There are two possible pairs of neighboring bit-strings to consider: a pair of the form $x = (1^r 0^{k-r}, y)$ and $x' = (1^{r-1} 0^{k-r+1}, y)$ or a pair of the form $x = (1^r 0^{k-r}, y)$ and $x' = (1^{r} 0^{k-r}, y')$ with $y$ and $y'$ neighbors. We begin with the first case. All we need to show is that $\norm{\hat{f}(x) - \hat{f}(x')} \leq 1$. We have 
\begin{equation}
    \norm{\hat{f}(x) - \hat{f}(x')} = \frac{1}{k}\norm{f(0^k,y) - f(1^k,y)} \leq \frac{1}{k}\norm{(0^k,y) - (1^k,y)} = 1
\end{equation}
where we used that $(0^k,y)$ and $(1^k,y)$ are realizable and that $f$ is contracting. Now for the second pair of bit strings we have
\begin{align}
     \norm{\hat{f}(x) - \hat{f}(x')} &= \norm{\left[\left(1 - \frac{r}{k}\right)f(0^k,y) + \frac{k}{r}f(1^k,y)\right] - \left[\left(1 - \frac{r}{k}\right)f(0^k,y') + \frac{k}{r}f(1^k,y')\right]}\\
     &\leq  \left(1 - \frac{r}{k}\right)\norm{f(0^k,y) - f(0^k,y')} + \frac{r}{k}\norm{f(1^k,y) - f(1^k,y')}\\
     &\leq  \left(1 - \frac{r}{k}\right)\cdot 1 + \frac{r}{k}\cdot 1 = 1
\end{align}
where we used the triangle inequality.
\end{proof}

\section{Discussion}
\label{sec:discussion}

In this paper, we have defined a new kind of contraction map, the \emph{real} contraction map. Let us recap the advantages that {\RCM}s have over the traditional, integral contraction maps:
\begin{itemize}
\item Their existence is invariant under merging and splitting terms in the inequality.
\item They define a convex program.
\item They do not spontaneously break symmetries of the inequality.
\item They can be extended from the realizable bit-strings to the full Boolean cube.
\item Most importantly, they exist for every HEI.
\end{itemize}
The proof for the last point also provides a simple algorithm to construct a graph that violates any entropy inequality that is \emph{not} an HEI. The paper \cite{Grimaldi:2026lbq} studied combinatorial properties of entropy inequalities based on iCMs; in a forthcoming paper \cite{Grimaldi:2026hopefully}, we will show that these combinatorial properties can be extended, in generalized form, to {\RCM}s.

\begin{table}[htbp]
\centering \[
\begin{array}{cccc||ccccccc}
5  &4  &4  &5  &4 &2  &3&2&1&2&2\\
 \hline
0 & 0 & 0 & 0 & 0 & 0 &0&0&0&0&0\\
1 & 0 & 0 & 0 & 0 & 1 &\frac23&\frac12&0&0&0\\
0 & 1 & 0 & 0 & 0 & 0&0&1&0&0&1 \\
1 & 1 & 0 & 0 & 0 & 1 &0&1&1&0&0\\
0 & 0 & 1 & 0 & 0 & 0 &0&1&0&0&1\\
1 & 0 & 1 & 0 & 0 & 1 &1&1&0&0&1\\
0 & 1 & 1 & 0 & 1 & 0 &0&1&0&0&1\\
1 & 1 & 1 & 0 & 0 & \frac12 &0&1&0&0&1
\end{array}
\qquad\qquad
\begin{array}{cccc||ccccccc}
5  &4  &4  &5  &4 &2  &3&2&1&2&2\\
 \hline
 0 & 0 & 0 & 1 & 0 & 0 &\frac23&0&0&1&\frac12\\
 1 & 0 & 0 & 1 & 0 & 1 &1&0&1&1&0\\
 0 & 1 & 0 & 1 & 0 & 0 &1&1&0&1&1\\
 1 & 1 & 0 & 1 & 0 & \frac12 &1&1&1&\frac12&0\\
 0 & 0 & 1 & 1 & 0 & 0 &0&0&1&1&1\\
 1 & 0 & 1 & 1 & 0 & \frac12 &1&0&1&\frac12&1\\
 0 & 1 & 1 & 1 & 0 & 0&0&1&0&\frac12&1\\
1 & 1 & 1 & 1 & 0 & 0&1&1&1&0&1
\end{array}
\]
\caption{\label{tab:juczech}
Contraction map reported in \cite{Ju:2026lyu} for the inequality \eqref{juczech} (eq.\ (14) of that paper), rewritten as an {\RCM} (or fCM). The numbers on the top line are the coefficients of the LHS and RHS terms, which are the weights for the $\ell^1$ norms with respect to which the map is a contraction.}
\end{table}

Due to the first point above, {\RCM}s offer the practical advantage that one is free to write an entropy inequality in whatever form is most convenient. For example, for the sake of compactness, one can work with the reduced form. To illustrate this advantage, in table \ref{tab:juczech} we rewrite as an {\RCM} the contraction map reported in \cite{Ju:2026lyu} for the following inequality (eq.\ (14) of that paper), making it considerably shorter and (in our view) more legible:
\begin{multline}\label{juczech}
5\ent{1345}+4\ent{2346}+4\ent{2357}+5\ent{1367} \\
\ge
4\ent{2}+2\ent{145}+3\ent{1356}+2\ent{23456}+\ent{1347}+2\ent{167}+2\ent{23567}\,.
\end{multline}

More importantly, we are hopeful that the additional structure this change of perspective provides will help in the quest to demystify the holographic entropy cone. The discovery of {\RCM}s points to a few interesting future directions.

\paragraph{Computational advantages:}
We showed that determining the validity of an entropy inequality is a convex program of feasibility type, and by Lagrange duality, finding an explicit graph violation can also be done algorithmically via a convex program. Due to the computational advantages of convex programs, we are hopeful that the use of {\RCM}s will \sout{drastically} speed up the search for new HEIs.

\paragraph{Primitive HEIs and iCMs:}
We established both balanced  \eqref{counterexample} and superbalanced \eqref{eq:MMIcounterexample} counterexamples to completeness of iCMs. Is there a primitive counterexample, i.e.\ a facet of the HEC which does not admit an iCM? A priori there seems to be no good reason for these particular HEIs to be protected; but a resolution to this question will greatly improve our knowledge of the extremal structure of the holographic entropy cone. 

\paragraph{Understanding the HEC as a classification of CMs:}
The above questions can be generalized further: now that the completeness of {\RCM}s is established, studying HEIs becomes equivalent to studying {\RCM}s. Is a classification of {\RCM}s possible, and if so, would it help us understand the mysterious general structure of the HEC? In particular, facets of the HEC correspond to inequalities that are ``just barely'' valid; therefore, one would expect them in some sense to ``just barely'' admit an rCM. Can this be made precise, and used to constrain or classify them?

\acknowledgments{
G.G. and M.H. were supported by the U.S. Department of Energy through award DE-SC0009986. M.H. was also supported by a Simons Visiting Chair at the Institut des Hautes Etudes Scientifiques. V.H. was supported in part by the U.S. Department of Energy through award DE-SC0009999 and by funds from the University of California. P.S. was supported by by the Israel Science Foundation under Grant No.\ 1192/24.
G.G. would like to thank the Institut des Hautes Etudes Scientifiques and the Perimeter Institute for Theoretical Physics for hospitality while this work was undertaken. 
M.H. and V.H. would also like to thank the Galileo Galilei Institute, and V.H. would like to thank the Aspen Center for Physics, for hospitality while this research was being completed.
ChatGPT Codex (OpenAI) and Claude (Anthropic) were used for searches for counterexamples and other numerical explorations for this paper. Otherwise AI tools were not used in the research or writing of this paper.
}

\appendix

\section{Superbalanced counterexample to iCM completeness}
\label{sec:noiCMforMMIsum}

In \cref{sec:counterexample}, we have presented a counterexample to iCM completeness based on taking a sum of four mutual informations (which are non-negative by subadditivity and Araki-Lieb).  While simple, the resulting HEI is universal (i.e.\ true for general quantum systems) and not balanced.  Here we demonstrate that neither of these attributes is necessary for confirming incompleteness, by presenting an analogous construction based on MMIs.

Consider the following HEI, written in the reduced form, for $\N=7$ party system:
\begin{multline}\label{eq:MMIcounterexample}
\ent{13}+\ent{14}+\ent{15}+\ent{16}+\ent{17}+\ent{23}+\ent{24}+\ent{25}+\ent{26}+\ent{27}\\
+\,\ent{35}+\ent{36}+\ent{37}+\ent{45}+\ent{46}+\ent{47}+\ent{57}+\ent{67}\\
+\,\ent{234567}+\ent{134567}+\ent{124567}+\ent{123567}+\ent{123467}+\ent{123457}\\
\ge\; 4\,\big(\ent{1}+\ent{2}+\ent{3}+\ent{4}+\ent{5}+\ent{6}+\ent{7}+\ent{1234567}\big)\\
+\,\ent{1357}+\ent{1467}+\ent{2367}+\ent{2457}\,.
\end{multline}
The reader can easily verify that this HEI is superbalanced.  In fact, both validity and superbalance follow immediately from rewriting \eqref{eq:MMIcounterexample} as a sum of MMIs (and dividing by the GCD=2).

To motivate the requisite combination and simplify notation, we group the 8 parties (including the purifier, here assigned to 8) into four pairs: 
$\{  \{1,2\}, \{3,4\}, \{5,6\}, \{7,8\} \}$ 
which we'll dub ``antipodal'', and construct the set $\mathcal{A}$ of all quadruplets which contain one member of each antipodal pair and have even sum:
\begin{equation}\label{eq:Adef}
\mathcal A=\big\{(a_1,a_2,a_3,a_4)\,|\ a_1\in\{1,2\},\ a_2\in\{3,4\},\ a_3\in\{5,6\},\ a_4\in\{7,8\},\
a_1+a_2+a_3+a_4\ \text{even}\big\}
\end{equation}
Using these, the HEI \eqref{eq:MMIcounterexample} can be rewritten as 
\begin{equation}\label{eq:mmisym}
\sum_{\substack{1\le i<j\le 8\\ \{i,j\}\ \text{not antipodal}}}\!\!\ent{ij}
\;\ge\; 4\sum_{i=1}^{8}\ent{i}\;+\;\frac12\sum_{a\in\mathcal A}\ent{a_1a_2a_3a_4}\,,
\end{equation}
where the $\frac12$ coefficient on the RHS arises from the fact that $\mathcal A$ consists of pairs of complementary quadruplets, with both members in each pair having the same entropy.
This can in turn be rearranged to
\begin{equation}\label{eq:mmisum}
\frac12\sum_{a\in\mathcal A}\Big[
-I_3(a_1 : a_2 : a_3)\,-\,I_3(a_1 : a_2 : a_4)\,-\,I_3(a_3 : a_4 : a_1a_2)
\Big] \ge 0\, ,
\end{equation}
where we use the shorthand for the tripartite information:
$I_3(i:j:k) \coloneq I_3(A_i:A_j:A_k)$.
Explicitly, there are eight of such $(a_1,a_2,a_3,a_4)$ quadruplets, namely
\begin{equation}\label{eq:Alist}
\mathcal A=\{  
(1,3,5,7), (1,3,6,8), (1,4,5,8), (1,4,6,7), (2,3,5,8), (2,3,6,7), (2,4,5,7), (2,4,6,8)\}\,, 
\end{equation}
and (twice) the HEI \eqref{eq:MMIcounterexample} is then composed of the 24 terms
\begin{equation}\label{eq:mmilist}
\begin{array}{l@{\qquad}l@{\qquad}l@{\qquad}l}
(1,3,5,7): & -I_3(1 : 3 : 5) & -I_3(1 : 3 : 7) & -I_3(5 : 7 : 13)\\
(1,3,6,8): & -I_3(1 : 3 : 6) & -I_3(1 : 3 : 8) & -I_3(6 : 8 : 13)\\
(1,4,5,8): & -I_3(1 : 4 : 5) & -I_3(1 : 4 : 8) & -I_3(5 : 8 : 14)\\
(1,4,6,7): & -I_3(1 : 4 : 6) & -I_3(1 : 4 : 7) & -I_3(6 : 7 : 14)\\
(2,3,5,8): & -I_3(2 : 3 : 5) & -I_3(2 : 3 : 8) & -I_3(5 : 8 : 23)\\
(2,3,6,7): & -I_3(2 : 3 : 6) & -I_3(2 : 3 : 7) & -I_3(6 : 7 : 23)\\
(2,4,5,7): & -I_3(2 : 4 : 5) & -I_3(2 : 4 : 7) & -I_3(5 : 7 : 24)\\
(2,4,6,8): & -I_3(2 : 4 : 6) & -I_3(2 : 4 : 8) & -I_3(6 : 8 : 24)
\end{array}
\end{equation}

To see that there is no iCM, let us write the bit strings corresponding to the unit form of \eqref{eq:MMIcounterexample}, where each RHS term with coefficient 4 gets expanded into four consecutive terms.  
To warm up, first consider the occurrence vectors.  For example, $f(x^{(i)})=y^{(i)}$ for $i=1,2,3,\ldots,7$ take the form:
\begin{align}
\begin{split}
    &f(11111,00000,00000,000,011111)=(1111,0000,0000,0000,0000,0000,0000,1111,1100)\\
    &f(00000,11111,00000,000,101111)=(0000,1111,0000,0000,0000,0000,0000,1111,0011)\\
    &f(10000,10000,11100,000,110111)=(0000,0000,1111,0000,0000,0000,0000,1111,1010)\\
    & \ldots \\
    &f(00001,00001,00100,111,111111)=(0000,0000,0000,0000,0000,0000,1111,1111,1111)
\end{split}
\end{align}
where we have included the commas for ease of orientation.
Now consider the (realizable) bit string 
\begin{equation}\label{eq:cxstring}
x'=(00000,00000,00000,000,111111) \, .
\end{equation}
Using the symmetries of \eqref{eq:MMIcounterexample} it is easy to check that
$\norm{x^{(i)}-x'}=6$ for all occurrence vectors, $i=1,\ldots, 8$.
The contractive property then requires that $\norm{f(x^{(i)})-f(x')}\le 6 \ \forall \ i$.  The only way to satisfy it on $i=1,\ldots,6$ as well as on $i=8$ (which is just $f(0^{24})=0^{36}$) is to take 
\begin{equation}\label{eq:fcxstring}
f(00000,00000,00000,000,111111) \stackrel{?}{=}(0000,0000,0000,0000,0000,0000,0000,1111,0000)
\end{equation}
But then contraction manifestly fails on $i=7$, which has $\norm{f(x^{(7)})-f(x')}=8>6$.  So no iCM exists for this HEI.  On the other hand, the fCM with 
\begin{equation}\label{eq:fcxstring2}
f(00000,00000,00000,000,111111) 
=(0000,0000,0000,0000,0000,0000,0000,1111,\tfrac12 \tfrac12 \tfrac12 \tfrac12)
\end{equation}
can be completed to a valid contraction.

\bibliographystyle{jhep}
\bibliography{references}
\end{document}